\documentclass[%
reprint,
superscriptaddress,
 amsmath,amssymb,
 aps,
prb,
]{revtex4-2}

\usepackage{graphicx}
\usepackage{dcolumn}
\usepackage{bm}

\usepackage[caption = false]{subfig}
\usepackage[utf8]{}
\usepackage{float}
\usepackage{amsmath}
\usepackage{amsfonts}
\usepackage{xcolor}
\usepackage{graphicx}

\usepackage[
    colorlinks=true,
    linkcolor=blue!55!black,
    citecolor=green!45!black,
    urlcolor=blue!45!black
]{hyperref}
\usepackage{orcidlink}

\begin{document}


\title{Critical Dynamics of Long-Range \texorpdfstring{$O(N)$}{O(N)} Models with Reversible Mode Coupling}


\author{Louie Hong Yao\,\orcidlink{0000-0001-6910-2951}}
\thanks{Equal contribution}
\email{lhyao731@gmail.com}
\affiliation{Department of Physics \& Center for Soft Matter and Biological Physics, Virginia Tech, Blacksburg, VA 24061, USA}

\author{Mohamed Swailem\,\orcidlink{0000-0002-4590-675X}}
\thanks{Equal contribution}
\affiliation{Department of Physics \& Center for Soft Matter and Biological Physics, Virginia Tech, Blacksburg, VA 24061, USA}
\affiliation{Laufer Center for Physical and Quantitative Biology, 
Stony Brook University, Stony Brook, NY 11794, USA}

\author{Uwe C. Täuber\,\orcidlink{0000-0001-7854-2254}}
\affiliation{Department of Physics \& Center for Soft Matter and Biological Physics, Virginia Tech, Blacksburg, VA 24061, USA}

\date{\today}

\begin{abstract}
Long-range interactions can qualitatively alter the equilibrium critical behavior of $O(N)$ systems, leading to distinct universality classes and interaction-range dependent critical exponents.
The corresponding critical dynamics is less well understood, especially when the order parameter is reversibly coupled to conserved symmetry generators.
We investigate a long-range variant of the Sasv\'ari--Schwabl--Sz\'epfalusy (SSS) model using the Janssen--De Dominicis response formalism and a one-loop renormalization group analysis.
We develop a joint perturbative expansion in $\epsilon = 2 \sigma - d$ and $\delta = 2 - \sigma$ that allows us to examine both the genuine long-range regime at fixed $0 < \sigma < 2$ and the short-range limit $\sigma \rightarrow 2$ within a unified framework.
Our analysis yields an infrared-stable interacting renormalization group fixed point at which the order parameter and conserved modes exhibit strong dynamic scaling with equal critical exponents $z_S = d/2 = z_M$, at least to one-loop order.
Remarkably, this coincides with the exact short-range SSS model result, demonstrating that strong dynamic scaling with universal critical exponents persists in the presence of long-range interactions despite different underlying renormalization group structures.
\end{abstract}

\maketitle

\section{Introduction}
\label{sec:intro}
Long-range interactions are of broad fundamental interest because they can qualitatively alter phase diagrams and ordering in condensed matter systems, and affect ensuing relaxation and
critical phenomena relative to short-range systems, caused by relieved dynamical constraints imposed by locality \cite{fisher1972critical,paulos2016conformal,tseng2016neutron,Slade_2017,defenu2020criticality,Giachetti_2023,zhou2024validity,mattes2024long}.
Recent advances in trapped-ion and Rydberg-atom quantum simulators have made long-range interacting many-body systems increasingly accessible under controlled experimental conditions \cite{blatt2012quantum,Monroe_2021,weimer2010rydberg,adams2019rydberg,scholl2021quantum}.
These platforms have enabled direct studies of correlation and information spreading, dynamical phase transitions, symmetry breaking, and other collective phenomena with tunable interaction range \cite{jurcevic2014quasiparticle,Jurcevic_2017,Zhang_2017,Feng_2023,chen2023continuous,schuckert2023observation,chen2025spectroscopy}.
Despite these advances, long-range systems remain challenging both computationally and theoretically:
Nonlocal couplings complicate large-scale calculations and enhance finite-size effects, while theoretically they invalidate standard local gradient expansions and can qualitatively modify the long-wavelength structure of the theory. 
Understanding the universal behavior of long-range interacting systems therefore remains an important problem in many-body and statistical physics.

Among the most extensively studied consequences of long-range interactions is their modification of critical phenomena. 
The seminal work of Fisher, Ma, and Nickel showed that the $O(N)$ model with sufficiently long-ranged interactions exhibits critical behavior distinct from its short-range counterpart, with critical exponents that depend on the interaction range \cite{fisher1972critical}.
Since then, the critical properties of long-range interacting systems have been investigated extensively using renormalization group methods based on field-theoretic representations, including conformal field theory, as well as efficient numerical approaches \cite{Slade_2017,defenu2020criticality,muller2022fast, Giachetti_2023,xiao2024twodimensional}.
These studies have established that changing the spatial interaction range may alter the equilibrium critical exponents and hence lead to novel universality classes.
Moreover, long-range interactions can qualitatively modify phase transitions in quantum and disordered systems \cite{dupuis2024superfluidboseglass}. 

Beyond equilibrium criticality, long-range interactions also have profound effects on critical dynamics.
Early studies of purely relaxational dynamics showed that the interaction range can directly affect dynamic scaling and modify critical relaxation features relative to short-range systems \cite{suzuki1973calculation,chen2000short,cannas2001dynamics,pagani2025study}.
Long-range interactions also alter the kinetics following a quench.
For phase ordering dynamics, they can modify both the characteristic growth law and the associated scaling functions, with qualitatively different behavior possible for conserved and nonconserved order parameters \cite{hayakawa1993ordering,hayakawa1993phase,lee1993phase,filipe1995gaussian,ishihara1994simulation,corberi2024ordering}.
Aging phenomena provide another example, where the scaling of two-time correlation functions and the corresponding autocorrelation exponents can depend on the interaction range \cite{christiansen2020aging, ghosh2023aging}.
Long-range L\'evy flight transport may also modify the kinetics and critical scaling of reaction--diffusion systems \cite{janssen1999levy,hinrichsen1999model,vernon2001branching,vernon2003long,janssen2008field}.
More recently, studies of long-range quantum systems have revealed a broad range of nonequilibrium phenomena, including anomalous correlation
spreading, modified relaxation following quantum quenches, suppressed equilibration, and novel dynamical phase transitions \cite{huang2023dynamical,defenu2023outofequilibrium,
zwettler2024nonequilibrium}.
In certain quantum-critical field theories, long-range spatial interactions may modify the dynamic critical exponent itself  \cite{benedetti2024dynamic,rong2026crossover}.
Together, these results show that the interaction range can affect not only the equilibrium universality class, but also the universal time scales and relaxation processes of a many-body system.

An important aspect of critical dynamics is the coupling between the order parameter and conserved quantities.
Conservation laws give rise to hydrodynamic modes whose relaxation becomes increasingly slow at long wavelengths.
When these modes interact reversibly with the critical order parameter, the resulting mode coupling can fundamentally alter the long-wavelength relaxation properties and thereby determine the asymptotic dynamic scaling \cite{halperin1969scaling,hohenberg1977theory,tauber2014critical}.
A notable example is the Sasv\'ari--Schwabl--Sz\'epfalusy (SSS) model, in which an $O(N)$-symmetric order parameter is reversibly coupled to the conserved generators of the rotational symmetry \cite{sasvari1975hydrodynamics,tauberdissertation,yao2022critical}.
The model describes time-reversible spin precession relevant to planar ferromagnets and corresponding mode couplings for superfluid $^4$He for $N=2$, and isotropic antiferromagnets for $N=3$, with similar terms also arising at structural phase transitions \cite{tauber1997critical,tauber2014critical}.
For the short-range model, the reversible mode coupling dominates the infrared dynamics and yields strong dynamic scaling with the  same exact dynamic critical exponent $z = d/2$ pertaining to all slow modes. 
The order parameter and conserved modes therefore share a common asymptotic time scale that is set by the mode coupling rather than by their separate dissipative relaxation processes.
For $N=3$, the predicted strong scaling is consistent with neutron-scattering measurements in the Heisenberg antiferromagnet RbMnF$_3$ \cite{sasvari1975hydrodynamics,de1978field,coldea1998critical,tauber2014critical}.
It is therefore natural to ask how this mode-coupling dominated strong dynamical scaling might be modified when the underlying $O(N)$ theory itself becomes long-ranged.

In this work, we investigate the critical dynamics of a long-range variant of the SSS model, which we denote by the acronym LRSSS, focusing on the intricate interplay between long-range interactions and reversible mode coupling terms.
The conserved fields enter the Hamiltonian only quadratically, so their coupling to the order parameter does not alter the equilibrium universality class, which remains that of the well-studied long-range $O(N)$ model \cite{fisher1972critical}.
We examine how this coupling affects the long-wavelength relaxation and dynamic scaling utilizing the Janssen--De Dominicis response functional formalism \cite{janssen1976lagrangean,dominicis1976technics,de1978field} and a perturbative one-loop renormalization group (RG) treatment.

That analysis reveals two distinct ultraviolet singularities in the field theory.
In addition to the usual long-range critical dimension $d_c = 2\sigma$, a second singularity arises from an analytic $p^2$ relaxation channel of the conserved mode, which acquires logarithmic singular behavior at dimension $d_c' = 2 + \sigma$.
These two upper critical dimensions approach each other as $\sigma \rightarrow 2$.
Following the double-expansion approach developed for related long-range crossover problems \cite{honkonen1989crossover,frey1999scaling,janssen1999exact,janssen2008field,chen2001short}, we perform a joint expansion in $\epsilon = d_c - d = 2 \sigma - d$ and $\delta = d_c' - d_c = 2 - \sigma$.
The resulting RG flow displays an infrared-stable interacting fixed point.
At this RG fixed point, the order parameter and conserved mode are locked to the same long-wavelength relaxation scale and exhibit strong dynamic scaling, $z_S = d/2 = z_M$ to one-loop order.
Intriguingly, this agrees with the exact result for the short-range SSS model, despite the qualitatively different relaxation dynamics and renormalization group structure.

The joint formulation also connects naturally to both limiting regimes $\epsilon \rightarrow 0$ and $\delta \rightarrow 0$.
At the short-range endpoint $\sigma \rightarrow 2$, it reproduces the conventional strong-scaling fixed point of the short-range SSS model.
For fixed $0 < \sigma < 2$, the second ultraviolet singularity remains separated from $d_c = 2 \sigma$, so the generated $p^2$ contribution is ultraviolet finite and does not require an independent running coupling.
The resulting fixed-$\sigma$ theory agrees with the joint expansion in their common regime of validity.
Thus, despite their different RG structures, both descriptions yield the same infrared strong-scaling exponent.

To understand the robustness of the ensuing strong-scaling behavior, we develop a scaling argument in the spirit of Halperin, Hohenberg, and Siggia \cite{halperin1976renormalization}. 
We posit that the Poisson-bracket structure of the reversible dynamics is preserved under coarse-graining, so that the reversible coupling continues to be governed by the same symmetry algebra at long wavelengths. 
Under this assumption, we show that the dynamic exponent is exactly $z_S = d/2 = z_M$ at a coupled strong-scaling fixed point where the reversible coupling remains finite and nonzero. 
Since this result does not depend on the scaling dimension of the order parameter, it explains why the same strong dynamic scaling emerges in both the long-range and short-range regimes, despite their quite different static critical behavior.

The remainder of the paper is organized as follows. 
Section~\ref{sec:mode-coupling} formulates the LRSSS dynamics and derives the response functions used in the subsequent analysis. 
Section~\ref{sec:one-loop flow} develops the one-loop renormalization group theory, including the joint $\epsilon$--$\delta$ expansion, the interacting fixed point, its infrared stability, and the resulting dynamic scaling. 
Section~\ref{sec:fixed_sigma} considers the fixed-$\sigma$ long-range regime and connects it to the crossover description. 
Section~\ref{sec:exact-argument} develops an exact scaling argument, independent of perturbation theory, to explain the robustness of the strong dynamic scaling behavior.
Finally, Section~\ref{sec:summary} summarizes the main results and discusses their broader implications and possible extensions. 
Technical details of the one-loop calculations and RG analysis are presented in Appendix~\ref{app:loop details}.

\section{Reversible mode couplings and long-range interactions}
\label{sec:mode-coupling}

We consider an $O(N)$-symmetric vector order parameter $\vec S$ with long-range interactions described by the Ginzburg--Landau Hamiltonian (LRGL)
\begin{equation}
    \mathcal{H}_{\mathrm{LRGL}} = \!\!\int\!\!\mathrm{d}^dx\!
    \left[\frac{r}{2} \vec{S}(x)^2\!
    + \frac{1}{2} \Big[(-\nabla^2)^{\sigma/4}\vec{S}(x)\Big]^2\!\!\!
    + \frac{u}{4!} \vec{S}(x)^4\right]\!.
\label{eq: lrgl hamiltonian}
\end{equation}
Fractional powers of the Laplacian are defined through their Fourier representation,
\begin{equation}
(-\nabla^2)^{\alpha/2} \longleftrightarrow |\mathbf{p}|^\alpha \, .
\end{equation}
The corresponding long-range interaction decays as $1 / r^{d + \sigma}$ with $\sigma > 0$.
Straightforward power counting gives the naive scaling dimensions
\begin{equation}
    [S] = \mu^{(d-\sigma)/2}\, ,\quad
    [u] = \mu^{2\sigma-d}\, ,\quad
    [r] = \mu^\sigma,
\end{equation}
where $\mu$ denotes an arbitrary momentum scale. 
The upper critical dimension is therefore
\begin{equation}
    d_c = 2\, \sigma\, ,
\end{equation}
above which the quartic interaction becomes irrelevant and the equilibrium critical behavior is governed by the Gaussian fixed point and thus mean-field scaling exponents \cite{fisher1972critical}. \\

\subsection{Long-Range SSS Model (LRSSS)}

We consider the SSS model for $N \ge 2$, which describes the critical dynamics of an $O(N)$-symmetric order parameter reversibly coupled to the $N (N-1) / 2$ conserved generators of the rotational symmetry group, represented by the antisymmetric fields $M_{ij} = -M_{ji}$. 
These fields are the conserved densities associated with the $O(N)$ symmetry and constitute the corresponding hydrodynamic modes. 
Through the reversible coupling, fluctuations of the order parameter and conserved generators interact dynamically, so that the long-wavelength relaxation need not be governed by the dissipative dynamics of the order parameter alone, but can instead be controlled by the coupled-mode dynamics. 
For the long-range $O(N)$ order parameter introduced above, the resulting theory is described by the Hamiltonian
\begin{equation}
    \mathcal{H} = \mathcal{H}_{\mathrm{LRGL}} + \frac{1}{2} \sum_{i<j} \int\mathrm{d}^dx\ M_{ij}(x)^2.
\label{eq: LRSSS hamiltonian}
\end{equation}
The following Poisson brackets define the equilibrium kinetics of the system:
\begin{equation}
\begin{aligned}
    &\{S_i(x), S_j(x')\} = 0, \\
    &\{S_i(x), M_{jk}(x')\} = g\, \Big[ \delta_{ij}S_k(x) - \delta_{ik}S_j(x) \Big] \delta^{(d)}(x-x')\, , \\
    &\{M_{ij}(x), M_{kl}(x')\} = -g \, \Big[ \delta_{ik}M_{jl}(x) + \delta_{jl}M_{ik}(x)\\
    &\qquad\qquad\qquad\quad -\delta_{il}M_{jk}(x) - \delta_{jk}M_{il}(x) \Big] \delta^{(d)}(x-x')\, .
\label{eq: poisson bracket}
\end{aligned}
\end{equation}

Combining dissipative relaxation together with the reversible mode couplings implied by Eq.~\eqref{eq: poisson bracket}, the full LRSSS stochastic dynamics can be written in the form of coupled nonlinear Langevin equations,
\begin{widetext} 
\begin{equation}
\begin{aligned}
\frac{\partial S_i(x,t)}{\partial t} &=
    -D\, \frac{\delta \mathcal{H}}{\delta S_i(x,t)} - g \, S_j(x,t)\, \frac{\delta \mathcal{H}}{\delta M_{ij}(x,t)} + \eta_i(x,t) \\
    &= -g \, S_j(x,t) \, M_{ij}(x,t) 
    -D \left[ \left( -\nabla^2 \right)^{\sigma/2} + r + \frac{u}{6} S_j(x,t)^2 \right] S_i(x,t) 
    + \eta_i(x,t)\ , \\
    \frac{\partial M_{ij}(x,t)}{\partial t} &= - \mathcal{L}_M\, \frac{\delta \mathcal{H}}{\delta M_{ij}(x,t)}
    -g \left[ S_i(x,t)\, \frac{\delta \mathcal{H}}{\delta S_j(x,t)} - S_j(x,t)\, \frac{\delta \mathcal{H}}{\delta S_i(x,t)} \right] 
    + \xi_{ij}(x,t) \\
    &= -g \left[ S_i(x,t) \left( -\nabla^2 \right)^{\sigma/2} S_j(x,t)
    - S_j(x,t) \left( -\nabla^2 \right)^{\sigma/2} S_i(x,t) \right]
    - \mathcal{L}_M M_{ij}(x,t) + \xi_{ij}(x,t)\ .
\end{aligned}
\label{eq: LRSSS langevin}
\end{equation}
\end{widetext}
Here, $\mathcal{L}_M$ denotes the dissipative operator of the conserved fields $M_{ij}$,
\begin{equation}
    \mathcal{L}_M = \lambda_\sigma \left( -\nabla^2 \right)^{\sigma/2}
    + \lambda_2 \left( -\nabla^2 \right).
\label{eq:M_kinetic_operator}
\end{equation}
We choose the nonanalytic term $\sim \lambda_\sigma$ to scale as $|p|^\sigma$, matching the bare scaling of the order-parameter relaxation. 
Thus, at the Gaussian level, the two dynamical sectors enter on equal footing, without either dissipative process being dominant. 
The analytic $p^2$ contribution $\sim \lambda_2$ is included because, even if it is not present in the original `bare' dynamics, it is generated by the reversible mode couplings under renormalization, as we will show below. 
Including this term therefore yields a consistent stochastic dynamics that is closed under renormalization. 
In momentum space,
\begin{equation}
    \mathcal{L}_M(p) = 
    \lambda_\sigma\, |p|^\sigma + \lambda_2\, p^2.
\end{equation}
Since $\mathcal{L}_M(p=0)=0$, both contributions preserve the conservation of $M_{ij}$.

The Gaussian white-noise terms $\eta_i$ and $\xi_{ij}$ have zero mean, and (setting $k_B T = 1$) their correlations are fixed by the fluctuation-dissipation relation as
\begin{equation}
\begin{aligned}
    \left\langle \eta_i(\mathbf{x},t)\, \eta_j(\mathbf{x}',t')   \right\rangle 
    =&\, 2D\, \delta^{(d)}(\mathbf{x}-\mathbf{x}')\, 
    \delta(t-t')\, \delta_{ij}, \\
    \left\langle \xi_{ij}(\mathbf{x},t)\, 
    \xi_{kl}(\mathbf{x}',t') \right\rangle 
    =&\, 2\mathcal{L}_M\, \delta^{(d)}(\mathbf{x}-\mathbf{x}')\, 
    \delta(t-t') \\
    &\times \left( \delta_{ik}\delta_{jl} - \delta_{il}\delta_{jk} \right),
\end{aligned}
\label{eq:noisecor}
\end{equation}
where the operator $\mathcal{L}_M$ acts on the spatial delta function. 
The same dissipative operator \eqref{eq:M_kinetic_operator} therefore governs both the deterministic relaxation of $M_{ij}$ and its equilibrium noise correlations.

We can now write down the corresponding Janssen--De~Dominicis response functional for the above set of Langevin equations \eqref{eq: LRSSS langevin}, encoded through the contributions linear in the auxiliary `response' fields $\tilde{S}_i$ and $\tilde{M}_{ij}$, while the contributions quadratic in the response fields represent the noise correlations \eqref{eq:noisecor} \cite{janssen1976lagrangean,dominicis1976technics,de1978field,tauber2014critical}:
\begin{widetext}
\begin{equation}
\begin{aligned}
    \mathcal{A} = \int\!\mathrm{d}t &\int\!\mathrm{d}^dx\ \bigg\{ 
    \sum_i \tilde{S}_i(x,t) \bigg( \partial_t + D \Big[ \left( -\nabla^2 \right)^{\sigma/2} + r + \frac{u}{6}\sum_j S_j(x,t)^2 \Big] \bigg) \, S_i(x,t)
    + \sum_{i<j} \tilde{M}_{ij}(x,t) \Big( \partial_t + \mathcal{L}_M \Big) M_{ij}(x,t) \\
    &\quad + g \sum_{i,j} \tilde{S}_i(x,t) S_j(x,t) M_{ij}(x,t) 
    + \frac{g}{2} \sum_{ij} \tilde{M}_{ij}(x,t) \left[ S_i(x,t) \left( -\nabla^2 \right)^{\sigma/2} S_j(x,t)
    - S_j(x,t) \left( -\nabla^2 \right)^{\sigma/2} S_i(x,t) \right] \\
    &\qquad\quad - D \sum_i \tilde{S}_i(x,t)^2 - \sum_{i<j} \tilde{M}_{ij}(x,t)\, \mathcal{L}_M \tilde{M}_{ij}(x,t) \bigg\} \ .
\end{aligned}
\end{equation}
\end{widetext}

\subsection{Response Functions}
To characterize the dynamical response of the order parameter and the conserved mode, we introduce external fields $h_i$ and $H_{ij} = -H_{ji}$ conjugate to $S_i$ and $M_{ij}$, respectively. 
The corresponding source contribution to the Hamiltonian reads
\begin{equation}
    \mathcal{H}^s  = -\int\! \mathrm{d}^dx \Big[ \sum_i h_i(x)\, S_i(x) + \sum_{i<j} H_{ij}(x)\, M_{ij}(x) \Big]\, . 
\end{equation}
These source fields modify both the dissipative and reversible terms in the Langevin equations. 
Their contributions to the Janssen--De Dominicis functional become
\begin{equation}
\begin{aligned}
    \mathcal{A}^s =& \int\! \mathrm{d}t \int\! \mathrm{d}^dx \ \bigg[ 
    - \sum_i D\tilde{S}_ih_i 
    - \sum_{i<j} \tilde{M}_{ij} \mathcal{L}_M H_{ij} \\    
    &-g \sum_{i,j} \tilde{S}_i S_j H_{ij} 
    - \frac{g}{2} \sum_{i,j} \tilde{M}_{ij} \left( S_i h_j - S_j h_i \right) \\
    &\qquad\quad\ - \frac{g}{2} \sum_{i,j,k} \tilde{M}_{ij} \left( M_{ik} H_{jk} -M_{jk} H_{ik} \right) \bigg]\ .
\end{aligned}
\end{equation}
We denote averages evaluated with the full action $\mathcal{A} +\mathcal{A}^{s}$ by $\langle\cdots\rangle_s$. 
The linear order parameter response functions therefore are
\begin{equation}
    \begin{aligned}
        &\chi_{ij}(x,t;x',t') = \left.\frac{\delta\langle S_i(x,t)\rangle_s}{\delta h_j(x',t')}\right|_{h=0=H} \\
        &\ = D \, \langle S_i(x,t) \tilde{S}_j(x',t') \rangle 
        - g \sum_k \langle S_i(x,t)\, [\tilde{M}_{jk} S_k](x',t') \rangle\ ,
        \end{aligned}
\end{equation}
while for the conserved fields
\begin{equation}
    \begin{aligned}
        &R_{ij,kl}(x,t;x',t') = \left.\frac{\delta\langle M_{ij}(x,t) \rangle_s}{\delta H_{kl}(x',t')}\right|_{h=0=H} \\
        &= \langle M_{ij}(x,t)\, [\mathcal{L}_M \tilde{M}_{kl}](x',t') \rangle \\
        &\quad + g \, \langle M_{ij}(x,t)\, [\tilde{S}_k S_l - \tilde{S}_l S_k](x',t') \rangle \\
        &\quad + g \sum_n \langle M_{ij}(x,t)\, [\tilde{M}_{kn} M_{ln} - \tilde{M}_{ln} M_{kn}](x',t') \rangle \ .
    \end{aligned}
\end{equation}

The response functions defined above retain the tensor structure imposed by the $O(N)$ symmetry. 
For the order parameter, rotational invariance requires the response to be proportional to $\delta_{ij}$, while for the antisymmetric conserved fields the corresponding invariant tensor is $\delta_{ik} \delta_{jl} -\delta_{il} \delta_{jk}$. 
The remaining dynamical information can therefore be encoded in two scalar response kernels, $I_\chi$ and $I_R$ \cite{sasvari1975hydrodynamics,tauber2014critical}. 
In momentum-frequency space, the response functions take the form
\begin{equation}
\begin{aligned}
    R_{ij,kl}(p,\omega) &= \left( \delta_{ik} \delta_{jl} - \delta_{il} \delta_{jk} \right)
    \frac{I_R(p,\omega)}{-i \omega + I_R(p,\omega)} \ , \\
    \chi_{ij}(p,\omega) &= \delta_{ij} \, \frac{I_\chi(p,\omega)}{-i \omega + \chi(p)^{-1} \, I_\chi(p,\omega)} \ ,
\end{aligned}
\end{equation}
where $\chi_{ij}(p) = \delta_{ij}\, \chi(p)$ denotes the static order parameter susceptibility. 
For the conserved sector, $I_R(p,\omega)$ determines the relaxation rate of the generators, whereas $\chi(p)^{-1}\, I_\chi(p,\omega)$ sets the corresponding relaxation scale of the order parameter. 
These functional representations also ensure that the zero-frequency responses reduce to the equilibrium static susceptibilities in each sector; for the conserved fields, $R(p) = 1$. 
At the Gaussian level, these kernels are simply $I_R = \lambda_\sigma\, |p|^\sigma + \lambda_2\, p^2$ and $I_\chi = D$; the reversible mode coupling generates fluctuation corrections to both quantities.

\begin{figure}[t]
    \centering
    \includegraphics[scale=0.7]{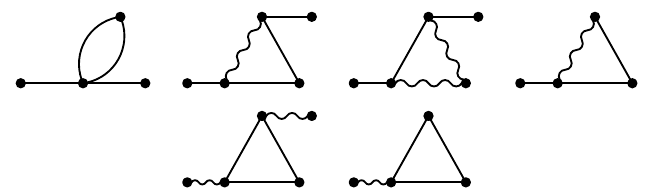}
    \caption{All one-loop order fluctuation contributions to the dynamical response functions $\chi_{ij}$ and $R_{ij,kl}$. 
    The order parameter $S$ is represented by solid lines while the conserved mode $M$ is represented by wavy lines. 
    In our convention, time and hence momentum flow from right to left in Feynman diagrams.}
    \label{feyn}
\end{figure}

The perturbative calculation of the response functions can therefore be reduced to determining $I_R$ and $I_\chi$. 
We evaluate these kernels to one-loop order using the diagrams shown in Fig.~\ref{feyn}, where solid and wavy lines denote the order parameter and conserved fields, respectively. 
To this order, the kernels are
\begin{equation}
\begin{aligned}
    &I_R(p,\omega) = \lambda_\sigma p^\sigma + \lambda_2 p^2 + 2g^2 \\
    &\times \int_k \frac{(p-k)^\sigma - k^\sigma}{(k^\sigma + r) \left[ -i \omega + D k^\sigma + D (k-p)^\sigma + 2 D r \right]} \ , \\
    &I_\chi(p,\omega) = D + (N-1) g^2 \int_k \frac{1}{(k^\sigma+r)} \\
    &\times \frac{1}{\left[ -i \omega + D (k^\sigma + r) + \lambda_\sigma (p-k)^\sigma + \lambda_2 (p-k)^2 \right]} \ ,
\end{aligned}
\label{1loopResponse}
\end{equation}
where $\int_k = \int \mathrm{d}^dk / (2 \pi)^d$.
In the zero-frequency limit, these expressions reduce to the corresponding equilibrium static responses $R_{ij,kl}(p,0) = \delta_{ik} \delta_{jl} - \delta_{il} \delta_{jk}$ and $\chi_{ij}(p,0) = \delta_{ij} \, \chi(p)$.
The one-loop corrections contained in $I_R$ and $I_\chi$ determine how the kinetic coefficients are renormalized and therefore provide the basis for constructing the renormalization group flow of the coupled dynamics.

\section{One-loop RG flow and infrared asymptotics}
\label{sec:one-loop flow}

The one-loop response kernels derived above contain ultraviolet (UV) singularities that may be used to infer the scale dependence of the kinetic coefficients and the reversible mode coupling. 
We now extract these singular contributions, construct the corresponding renormalization group flow, and analyze the ensuing asymptotic infrared (IR) scaling behavior.

\subsection{One-loop renormalization and RG flow}

The static LRGL theory has upper critical dimension $d_c = 2\sigma$, so the usual long-range expansion is organized by $\epsilon = 2\sigma-d$.
We introduce renormalized kinetic coefficients, couplings, and conserved-mode fields through
\begin{equation}
    \begin{aligned}
    D_R &= Z_D D \, , \quad
    \lambda_{\sigma,R}=Z_{\lambda_\sigma}\lambda_\sigma \, , \quad
    \lambda_{2,R}=Z_{\lambda_2}\lambda_2\mu^\delta \, ,\\
    g_R^2 &= Z_g\,g^2K_d\mu^{-\epsilon}\, , \quad
    u_R=Z_u uK_d\mu^{-\epsilon} \, ,\\
    M_R &= Z_M M \, , \quad
    \tilde{M}_R=Z_{\tilde{M}}\tilde{M} \, ,
    \end{aligned}
\end{equation}
where $K_d=S_d/(2\pi)^d$, $S_d=2\pi^{d/2}/\Gamma(d/2)$, $\delta = 2-\sigma$, and $\mu$ denotes the (arbitrary) renormalization scale.

The conserved generators $M_{ij}$ remain statically noncritical. 
Since they enter the Hamiltonian only quadratically and have no static coupling to the order parameter, their static correlations receive no fluctuation corrections, i.e., $Z_M=1$. 
The corresponding response field renormalization likewise yields $Z_{\tilde M}=1$. 
The reversible coupling $g$ is fixed by the Poisson-bracket structure of the $O(N)$ symmetry and therefore has no independent renormalization either, $Z_g=1$. 
The static interaction strength $u$ is renormalized separately by the equilibrium LRGL theory \cite{fisher1972critical} and does not enter the one-loop renormalization of the kinetic coefficients considered here.

We first examine the renormalization of the conserved-mode kinetic coefficients. 
At zero frequency, we write the conserved-mode response kernel as
\begin{equation}
    I_R(p,0) = \lambda_\sigma p^\sigma + \lambda_2 p^2
    + \Sigma_M(p,0) \, ,
\end{equation}
where $\Sigma_M(p,0)$ denotes the fluctuation correction generated by the reversible mode coupling. 
Its ultraviolet expansion is analytic in the external momentum, with leading contribution
\begin{equation}
    \Sigma_M(p,0) \sim \frac{g^2\sigma^2}{2dD}\, p^2 \int_k
    \frac{k^{2\sigma-2}}{(k^\sigma+r)^3}\ .
\end{equation}
The UV expansion therefore begins at order $p^2$ and contains no divergence proportional to the nonanalytic operator $p^\sigma$; consequently, $Z_{\lambda_\sigma}=1$.

The analytic $p^2$ contribution has a distinct ultraviolet singularity. 
The momentum integral above becomes logarithmically divergent at $d=\sigma+2$.
This introduces a second ultraviolet scale in addition to the long-range critical dimension $d_c=2\sigma$. 
Near the short-range endpoint $\sigma=2$, the two singular dimensions approach one another. 
We therefore define
\begin{equation}
    \delta=2-\sigma \, , \quad
    \bar{\epsilon} = \sigma+2-d = \epsilon+\delta \, ,
\end{equation}
and organize the resulting crossover theory as a joint expansion in $\epsilon$ and $\delta$.

In the joint expansion about $(\sigma,d)=(2,4)$, the residue of the $p^2$ pole is evaluated at the expansion point, giving
\begin{equation}
    Z_{\lambda_2} = 1 + \frac{g^2K_d}{2D\lambda_2} \,
    \frac{\mu^{-\bar{\epsilon}}}{\bar{\epsilon}} + O(g^4) \, .
\label{eq:Zlambda2_main}
\end{equation}
The analytic relaxation channel is therefore generated by the reversible mode coupling even when it is not present in the original microscopic dynamics.

We next consider the renormalization of the order parameter kinetic coefficient $D$. 
Since the one-loop correction involves the conserved-mode propagator, it depends on both kinetic coefficients $\lambda_\sigma$ and $\lambda_2$.
It is therefore convenient to introduce the dimensionless dynamic couplings
\begin{equation}
    \rho_\sigma = \frac{\lambda_{\sigma,R}}{D_R} \, , \quad
    \rho_2 = \frac{\lambda_{2,R}}{D_R} \, , \quad
    h_R = \frac{g_R^2}{D_R^2} \ .
\label{eq:dynamic_couplings}
\end{equation}
The ratios $\rho_\sigma$ and $\rho_2$ compare the rates in the two conserved-mode relaxation channels with the order parameter relaxation, while $h$ measures the strength of the reversible coupling relative to the dissipative dynamics.

At large internal momentum $q$, the one-loop correction to $D$ before counter-term subtraction takes the asymptotic form
\begin{equation}
    \frac{\Sigma_{\chi,\mathrm{UV}}^{(1)}}{D_R} \sim (N-1) h_R
    \int_1^\infty \frac{\mathrm{d}q\,q^{-1-\epsilon}}
    {1+\rho_\sigma+\rho_2 q^\delta} \ ,
\label{eq:D_UV_main}
\end{equation}
where $\Sigma_{\chi,\mathrm{UV}}^{(1)}$ denotes the UV fluctuation contribution, expressed in terms of one-loop renormalized couplings.
The effective coupling $h_R$ here differs from the conventional choice in the short-range SSS model; similar modifications are also useful in generalized non-equilibrium SSS dynamics \cite{tauber1997critical}.

The renormalization of $D$ retains the dependence on both conserved-mode relaxation channels. 
Its renormalization factor can be written as
\begin{equation}
    Z_D = 1 + (N-1) \frac{h_R}{\epsilon} \,
    \Phi(\delta/\epsilon;\rho_\sigma,\rho_2) + O(h^2) \, ,
\end{equation}
where the crossover function $\Phi$ is defined as
\begin{equation}
    \Phi(x;\rho_\sigma,\rho_2) = \int_0^\infty \mathrm{d}s\
    \frac{e^{-s}}{1+\rho_\sigma+\rho_2\, e^{xs}} \ .
\end{equation}
Although $Z_D$ depends on the full crossover structure, its logarithmic derivative takes a simple form at one-loop order. 
We define the anomalous dimensions of the kinetic coefficients by
\begin{equation}
    \zeta_X = \left. \mu \frac{\partial}{\partial\mu} \ln X_R 
    \right|_0 , \quad X\in\{D,\lambda_\sigma,\lambda_2\} \, ,
\end{equation}
where the derivative is taken at fixed bare parameters. 
Combining the renormalization of $D$, $\lambda_\sigma$, and $\lambda_2$, we obtain
\begin{equation}
    \zeta_D = -\frac{(N-1)h_R}{1+\rho_\sigma+\rho_2} \, , \quad
    \zeta_{\lambda_\sigma}=0 \, , \quad
    \zeta_{\lambda_2} = \delta-\frac{h_R}{2\rho_2} \, .
\label{eq:dynamic_anomalous_dimensions}
\end{equation}
The vanishing of $\zeta_{\lambda_\sigma}$ reflects the absence of a $p^\sigma$ counter-term, whereas the nonzero $\zeta_{\lambda_2}$ results from the fluctuation-generated analytic relaxation channel.

Combining these anomalous dimensions with the canonical scaling of the dimensionless couplings gives the corresponding RG beta functions,
\begin{equation}
\begin{aligned}
    \beta_{\rho_\sigma} &= \rho_\sigma \,
    \frac{(N-1)h_R}{1+\rho_\sigma+\rho_2} \, , \\
    \beta_h &= h_R \left[ -\epsilon + 
    \frac{2(N-1)h_R}{1+\rho_\sigma+\rho_2} \right] , \\
    \beta_{\rho_2} &= \rho_2 \left[ \delta +
    \frac{(N-1)h_R}{1+\rho_\sigma+\rho_2} \right] 
    - \frac{h_R}{2} \, .
\end{aligned}
\label{eq:dynamic_beta_functions}
\end{equation}
The term $-h_R/2$ in $\beta_{\rho_2}$ explicitly shows that $\rho_2 = 0$ is not preserved by the RG flow when the reversible mode coupling is finite. 
Thus, even if the conserved mode is microscopically endowed only with long-range relaxation, an analytic diffusive contribution is inevitably generated under coarse-graining.

\subsection{RG fixed points and IR stability}

We now consider the finite interacting fixed point with nonzero mode coupling $h^*\neq0$. 
From $\beta_{\rho_\sigma}=0$, one immediately obtains $\rho_\sigma^* = 0$.
The condition $\beta_h=0$ then gives
\begin{equation}
    h^* = \frac{\epsilon}{2(N-1)} \left(1+\rho_2^*\right).
\label{eq:h_fixed_main_relation}
\end{equation}
Substituting this relation into $\beta_{\rho_2}=0$ and solving the equations gives
\begin{equation}
    \rho_2^* = \frac{\epsilon}{4(N-1)\delta+(2N-3)\epsilon} \, .
\label{eq:rho2_fixed_main}
\end{equation}
The corresponding fixed-point value of the mode-coupling strength is
\begin{equation}
    h^* = \frac{\epsilon(\epsilon+2\delta)}
    {4(N-1)\delta+(2N-3)\epsilon} \, .
\label{eq:h_fixed_main}
\end{equation}
Thus, for nonzero $h^*$, $\rho_\sigma^*=0$ but $\rho_2^*\neq0$. 
Relative to the critical order-parameter relaxation scale, the direct long-range relaxation channel of the conserved mode is suppressed in the infrared, while the fluctuation-generated short-range channel remains finite.

We next examine the stability of the interacting fixed point by linearizing the beta functions about $(\rho_\sigma^*,h^*,\rho_2^*)$. Since $\rho_\sigma^*=0$, the $\rho_\sigma$ direction decouples to linear order, with eigenvalue
\begin{equation}
    \omega_\sigma = \frac{(N-1)h^*}{1+\rho_2^*}
    = \frac{\epsilon}{2}>0.
\end{equation}
For the remaining $(h,\rho_2)$ sector, using the fixed-point conditions
\begin{equation}
    \frac{(N-1)h^*}{1+\rho_2^*} = \frac{\epsilon}{2} \, , \quad
    \rho_2^* \left( \delta+\frac{\epsilon}{2} \right)
    = \frac{h^*}{2} \, ,
\end{equation}
the stability matrix becomes
\begin{equation}
    \Omega_{h2} = \begin{pmatrix}
    \epsilon & -\dfrac{\epsilon h^*}{1+\rho_2^*} \\[2mm]
    -\dfrac{\delta\rho_2^*}{h^*} & \quad
    \delta+\dfrac{\epsilon}{2(1+\rho_2^*)}
    \end{pmatrix}.
\label{eq:stability_matrix_main}
\end{equation}
Its trace and determinant are
\begin{align}
    \operatorname{tr}\Omega_{h2} &= \epsilon+\delta
    + \frac{\epsilon}{2(1+\rho_2^*)} > 0 \, , \\
    \det\Omega_{h2} &=
    \frac{\epsilon\left(\delta+\epsilon/2\right)}{1+\rho_2^*} 
    > 0 \, .
\end{align}
Thus, for $\epsilon>0$ and $\delta\ge0$, the two eigenvalues of the $(h,\rho_2)$ block have positive real parts. 
Together with $\omega_\sigma>0$, the interacting fixed point is thus infrared-stable.\\

\subsection{Dynamic critical exponents}

We now determine the long-wavelength relaxation scales at the infrared-stable interacting fixed point. For the order parameter, the characteristic frequency is set by
$\Omega_S(p)\sim D_R(p)p^\sigma$. At the fixed point,
\begin{equation}
    \zeta_D^* = -\frac{(N-1)h^*}{1+\rho_2^*} 
    = -\frac{\epsilon}{2} \, ,
\end{equation}
so that $D_R(p)\sim p^{-\epsilon/2}$. 
The critical renormalization of the kinetic coefficient therefore accelerates the order parameter dynamics relative to its bare $p^\sigma$ scaling,
\begin{equation}
    \Omega_S(p) \sim p^{\sigma-\epsilon/2} 
    = p^{z_S} \, , \quad z_S = \frac{d}{2} \, .
\label{eq:zS}
\end{equation}

The conserved mode contains two competing relaxation channels. 
The nonanalytic contribution is not renormalized, since
$\zeta_{\lambda_\sigma}=0$, and therefore retains its bare scaling $\lambda_{\sigma,R}p^\sigma\sim p^\sigma$. 
The fluctuation-generated analytic channel behaves differently: 
Since $\rho_2$ approaches a finite fixed-point value, its kinetic coefficient scales together with $D_R$ according to
$\zeta_{\lambda_2}^*=\zeta_D^*=-\epsilon/2$. 
Consequently,
\begin{equation}
    \lambda_{2,R}(p)p^2 p^{-\delta} \sim p^{2-\delta-\epsilon/2}
    = p^{z_M} \, , \quad z_M = \frac{d}{2} \, .
\label{eq:M_SR_scaling}
\end{equation}
Although the analytic $p^2$ operator is subleading by bare power
counting for $0<\sigma<2$, its coefficient acquires a nontrivial scale dependence through the reversible mode coupling. 
The resulting relaxation rate therefore vanishes as $p^{d/2}$ rather than as $p^2$.
Moreover, since $d/2=\sigma-\epsilon/2<\sigma$ for $\epsilon>0$, this contribution also vanishes more slowly than the unrenormalized $p^\sigma$ term and hence dominates the conserved-mode dynamics in the infrared ($p \to 0$).
The conserved mode is therefore governed by the same asymptotic frequency scale as the order parameter,
\begin{equation}
    z_M=z_S=\frac{d}{2} \, ,
\end{equation}
to one-loop order. 
The reversible mode coupling thus locks the two sectors to a common relaxation scale, implying strong dynamic scaling, despite the different momentum dependencies of their bare dissipative terms.

\subsection{All-order perturbative scaling relation}

While the results obtained so far are based on a one-loop calculation, the dynamic scaling relation \eqref{eq:zS} can be extended to all orders in perturbation theory. 
Indeed, the running effective mode coupling is governed by the exact beta function
\begin{equation}
    \beta_h=h_R\left(-\epsilon-2\zeta_D\right).
\end{equation}
For a finite nonzero fixed-point value $h_R^* \neq 0$, the condition $\beta_h=0$ gives $\zeta_D^*=-\epsilon/2$. In the long-range scaling regime, this yields
\begin{equation}
    z_S=\sigma+\zeta_D^*=\sigma-\frac{\epsilon}{2}=\frac{d}{2}.
\end{equation}
Assuming strong dynamic scaling, the conserved mode shares the same dynamical exponent, and hence $z_M=z_S=d/2$ holds to all orders in perturbation theory.

\subsection{Short-range limit}

We conclude this section by examining how the short-range SSS fixed point is recovered as $\delta\to0$, or equivalently $\sigma\to2$. 
In this limit, the two conserved-mode kinetic operators both reduce to $p^2$.
The interacting fixed point becomes
\begin{equation}
    \rho_2^*=\frac{1}{2N-3} \, , \quad
    h^*=\frac{\epsilon}{2N-3} \, .
\end{equation}
Introducing the conventional short-range variables
\begin{equation}
    w=\frac{D}{\lambda_2}=\rho_2^{-1} \, , \quad
    f=\frac{g^2}{D\lambda_2}=\frac{h}{\rho_2} \, ,
\end{equation}
we recover
\begin{equation}
    w^*=2N-3 \, , \quad f^*=\epsilon \, ,
\end{equation}
which is the standard strong-scaling fixed point of the short-range SSS model. 
The dynamic exponents likewise reduce to $z_M=z_S=d/2$ \cite{sasvari1975hydrodynamics,de1978field,tauber2014critical}.

\section{Fixed-\texorpdfstring{$\sigma$}{sigma} long-range theory}
\label{sec:fixed_sigma}

The joint expansion is required when the two ultraviolet singularities at $d=2\sigma$ and $d=\sigma+2$ approach each other near $\sigma=2$.
There is, however, a distinct controlled long-range regime in which $\sigma<2$ is held fixed and only $\epsilon=2\sigma-d$ is taken to zero~\cite{fisher1972critical}.
In this case,
\begin{equation}
    \bar{\epsilon} = \sigma+2-d = \epsilon+(2-\sigma)
\end{equation}
remains finite as $\epsilon\rightarrow0$. 
The one-loop conserved-mode self-energy is therefore UV-finite at $d=2\sigma$ and does not require an independent running kinetic coefficient. 
Instead, it contributes a finite correction to the full conserved-mode response.

The fixed-$\sigma$ theory can consequently be formulated in terms of
\begin{equation}
    \rho_\sigma = \frac{\lambda_{\sigma,R}}{D_R} \, , \quad
    h_R = \frac{g_R^2}{D_R^2} \, .
\end{equation}
The dynamic RG flow is then controlled by the ratio $\rho_\sigma$ and the effective mode-coupling strength $h_R$. 
The nonanalytic conserved-mode coefficient itself is not renormalized,
\begin{equation}
    Z_{\lambda_\sigma}=1,
\end{equation}
whereas the order-parameter kinetic coefficient acquires the one-loop correction
\begin{equation}
    Z_D = 1 + \frac{(N-1)h_R}{(1+\rho_\sigma)\epsilon} 
    + O(h^2) \, .
\end{equation}
Thus, even though $\lambda_\sigma$ acquires no anomalous fluctuation correction, the ratio $\rho_\sigma$ becomes scale-dependent through the renormalization of $D_R$. 
Combining this with the canonical scaling of $h$ gives
\begin{equation}
\begin{aligned}
    \beta_{\rho_\sigma} &= \rho_\sigma \,
    \frac{(N-1)h_R}{1+\rho_\sigma} \, , \\
    \beta_h &= h_R\left[ -\epsilon 
    + \frac{2(N-1)h_R}{1+\rho_\sigma} \right].
\end{aligned}
\label{eq:fixed_sigma_beta}
\end{equation}

Besides the Gaussian fixed point $h^*=0$, these flow equations admit an interacting fixed point
\begin{equation}
    \rho_\sigma^*=0 \, , \quad h^*=\frac{\epsilon}{2(N-1)} \, .
\label{eq:fixed_sigma_fp}
\end{equation}
The fixed-point value $\rho_\sigma^*=0$ means that the direct conserved-mode relaxation scale becomes small relative to the renormalized order-parameter relaxation scale. 
Yet the finite value of $h^*$ shows that the reversible coupling remains dynamically relevant. 
Evaluating the anomalous dimension of $D_R$ at this fixed point gives $\zeta_D^*=-\epsilon/2$.
The order-parameter relaxation rate therefore scales as
\begin{equation}
    \Omega_S(p) \sim D_R(p)p^\sigma 
    \sim p^{\sigma-\epsilon/2} = p^{d/2} \, ,
\end{equation}
and hence $z_S=d/2$.

For the conserved mode, the UV-finite one-loop
self-energy is essential. 
At criticality, the RG-improved response can be written as
\begin{equation}
    I_R(p,0) = D_R(p)p^\sigma
    \left[ \rho_\sigma(p) + 2h_R(p)C_\sigma \right],
\label{eq:fixed_sigma_response}
\end{equation}
where $C_\sigma$ is finite for any fixed $0<\sigma<2$. 
Along the infrared flow, $\rho_\sigma(p)\rightarrow0$ while $h_R(p)\rightarrow h^*>0$.
Thus the bare conserved-mode kinetic contribution becomes subleading, whereas the finite mode-coupling correction remains of order $D_R(p)p^\sigma$. 
The conserved field is therefore governed by the same IR frequency scale as the order parameter, i.e., $\Omega_M(p)\sim D_R(p)p^\sigma$, which gives again
\begin{equation}
    z_M=z_S=\frac{d}{2} \, .
\label{eq:fixed_sigma_strong_scaling}
\end{equation}

Note that the fixed-$\sigma$ and joint expansions are simultaneously controlled in the regime
\begin{equation}
    \epsilon\ll\delta=2-\sigma\ll1 \, .
\end{equation}
Here $\delta\ll1$ places the system close enough to the short-range endpoint for the joint expansion to apply, while $\epsilon\ll\delta$ keeps the second ultraviolet singularity parametrically separated from $d=2\sigma$, so that the fixed-$\sigma$ description remains valid.
In this overlap regime, the interacting fixed point of the joint theory reduces to
\begin{equation}
    \rho_2^* = \frac{\epsilon}{4(N-1)\delta} \, , \quad
    h^* = \frac{\epsilon}{2(N-1)} \, .
\end{equation}
The quantity $\rho_2^*$ measures the strength of the fluctuation-generated analytic relaxation channel when it is retained as an independent running coupling.

In the fixed-$\sigma$ formulation, the same channel is not introduced as a separate coupling because its contribution is UV-finite. 
Instead, it appears in the finite part of the conserved-mode self-energy through the amplitude $C_\sigma$. 
As the short-range endpoint is approached ($\sigma\to2$),
\begin{equation}
    C_\sigma = \frac{1}{4\delta} \, ,
\end{equation}
so that the corresponding mode-coupling contribution becomes
\begin{equation}
    2h^*C_\sigma = \frac{\epsilon}{4(N-1)\delta} = \rho_2^* \, .
\end{equation}
Thus the running analytic coefficient in the joint expansion matches the finite self-energy contribution in the fixed-$\sigma$ theory. 
The two formulations therefore describe the same fluctuation-generated local relaxation channel, differing only in whether it is represented as an independent running coupling or kept as a finite correction to the conserved mode response. 
Their agreement in the overlap regime connects the fixed-$\sigma$ long-range theory continuously to the crossover description.   

\section{Scaling argument}
\label{sec:exact-argument}

The one-loop strong dynamic scaling result $z_S=z_M=d/2$ can be understood from an insightful scaling argument based on the Poisson bracket structure of the reversible dynamics \cite{halperin1976renormalization}. 
Consider a coarse-graining transformation $\mathbf{x}'=\mathbf{x}/b$ and $t'=t/b^z$, with rescaled block variables
\begin{equation}
S'_i=b^{\Delta_S}\langle S_i\rangle_b \, , \quad
M'_{ij}=b^{\Delta_M}\langle M_{ij}\rangle_b \, ,
\end{equation}
where $\langle\cdots\rangle_b$ denotes the average over a spatial block of linear size $b$.

Since the Poisson brackets Eq.~\eqref{eq: poisson bracket} are linear in the fields $S_i$ and $M_{ij}$, the block averages obey the same algebra exactly. 
Rescaling the block variables then gives
\begin{equation}
\begin{aligned}
&\{S'_i(\mathbf{x}'),M'_{jk}(\mathbf{y}')\}\\
&\quad=b^{\Delta_M-d}g
\left(\delta_{ij}S'_k-\delta_{ik}S'_j\right)
\delta^{(d)}(\mathbf{x}'-\mathbf{y}') \, ,
\end{aligned}
\end{equation}
with an identical scale factor for $\{M',M'\}$.
The scaling of the Poisson brackets therefore depends only on the dimension $\Delta_M$ of the conserved generators. 
Since $M_{ij}$ enter the equilibrium Hamiltonian \eqref{eq: LRSSS hamiltonian} only through the decoupled Gaussian term $\frac12\int d^dx\sum_{i<j}M_{ij}^2$, the scaling dimension is exactly $\Delta_M=d/2$. 
The coefficient of the rescaled Poisson brackets is thus $b^{\Delta_M-d}g=b^{-d/2}g$.

We now consider the reversible dynamics generated by the Poisson brackets and the Hamiltonian. 
Assuming that the preserved Poisson bracket structure continues to govern the leading reversible terms after coarse-graining (which in the RG language amounts to a nonzero fixed point $h^*$), the rescaled equation of motion contains
\begin{equation}
\partial_{t'}S'_i = -b^{z+\Delta_M-d}gS'_jM'_{ij} + \ldots.
\end{equation}
Thus, including the rescaling of time, the reversible coupling transforms as
\begin{equation}
g'=b^{z-d/2}g.
\end{equation}
The same scaling also follows from the reversible equation for $M$.

At a coupled strong-scaling fixed point where the reversible coupling remains finite and nonzero, scale invariance requires $g'=g$. 
This yields
\begin{equation}
z_S=z_M=\frac{d}{2} \, .
\end{equation}
This result is independent of $\Delta_S$ and therefore universally applies to both short- and long-range static critical behavior.

\section{Summary and Discussion}
\label{sec:summary}

We have studied the near-equilibrium critical dynamics of a long-range $O(N)$-symmetric order parameter reversibly coupled to the conserved generators of the symmetry. 
The coupled dynamics contains two ultraviolet-singular structures, associated with the long-range critical dimension $d_c=2\sigma$ and an analytic $p^2$ contribution to the conserved-mode response that becomes logarithmically singular at $d=\sigma+2$. 
Since these singularities approach each other near the short-range endpoint, we formulate the theory using a joint expansion in $\epsilon=2\sigma-d$ and $\delta=2-\sigma$ \cite{janssen1999exact,frey1999scaling}.

The resulting RG flow shows that the reversible mode coupling generates the analytic $p^2$ relaxation channel, while the nonanalytic $p^\sigma$ kinetic term remains unrenormalized. 
The interacting fixed point is infrared-stable, with the generated analytic channel acquiring a scale dependence that renders it dominant over the direct $p^\sigma$ relaxation of the conserved mode. 
The order parameter and conserved mode are consequently governed by the same asymptotic relaxation scale, yielding strong dynamic scaling with the common dynamic exponent $z_M=z_S=d/2$ to one-loop order.

The same strong-scaling behavior persists across the different analytically tractable regimes of the theory. 
As $\sigma\rightarrow2$, the two conserved-mode kinetic operators become degenerate, and the interacting fixed point reduces to the conventional strong-scaling fixed point of the short-range SSS model \cite{sasvari1975hydrodynamics,de1978field,tauber2014critical}. 
For fixed $0<\sigma<2$, the second ultraviolet singularity remains separated from $d=2\sigma$, so the generated analytic contribution is UV-finite and does not require an independent running kinetic coefficient. 
Instead, the same fluctuation-generated relaxation channel appears through the finite part of the conserved-mode self-energy. 
The joint-expansion and fixed-$\sigma$ formulations therefore organize this contribution differently, but they agree where both descriptions apply and lead to identical infrared dynamic scaling.

The agreement between these different regimes can be understood more generally through the symmetry structure of the reversible dynamics. 
We take recourse to an exact scaling argument that does not rely on perturbation theory, under the assumption that the Poisson bracket structure continues to govern the leading reversible dynamics after coarse-graining. 
Under this assumption, a coupled strong-scaling fixed point with finite nonzero reversible coupling is governed by the exact dynamic critical exponent $z_M=z_S=d/2$, independent of the static scaling dimension of the order parameter. 
Still, whether this assumption holds generally beyond perturbation theory remains to be established.

Hence, a desirable extension would be to study the static and dynamic long-range to short-range crossovers consistently beyond one-loop order. 
At higher orders, the analytic short-range gradient term in the static sector must also be taken into account, and the static crossover is governed by the Sak criterion $\sigma_*=2-\eta_{\mathrm{SR}}$ \cite{sak1973recursion}. 
While the scaling argument constrains the dynamic exponent at a coupled strong-scaling fixed point, it does not establish the existence and stability of such a fixed point throughout the crossover regime. 
A higher-order RG analysis would clarify how the fixed-point structure evolves across the crossover and under what conditions the strong-scaling regime remains stable.

The symmetry-based argument also suggests a broader generality beyond the $O(N)$ models considered here. 
Similar reversible couplings between order parameters and conserved symmetry generators arise in systems with other continuous symmetries. 
Extending the analysis to these systems could help establish which aspects of the strong-scaling behavior follow generally from the underlying symmetry structure and which depend on the specific dynamical equations of the SSS model.


\section*{AI Usage Disclosure}
GPT-6 (OpenAI) and Claude Opus 5.5 (Anthropic) were used to perform an additional cross-check of the analytical calculations after the authors had independently verified them. 
These tools were also used to polish the writing and improve the clarity of the initial manuscript draft. 
The authors take full responsibility for the accuracy and content of the work.

\appendix

\begin{widetext}

\section{Details of the One-Loop Renormalization}
\label{app:loop details}

In this Appendix, we provide the details of the one-loop renormalization and renormalization-group analysis used in the main text. 
We derive the ultraviolet structure of the conserved-mode and order-parameter response functions, obtain the corresponding renormalization factors and RG beta functions, and analyze the interacting fixed point and its stability. 
For completeness, we repeat the necessary definitions and intermediate steps so that the derivation can be followed largely independently of the main text.

\subsection{Renormalization of the conserved-mode kinetic coefficients}
\label{app:M_kinetic_renormalization}

We first consider the renormalization of the two kinetic coefficients in the conserved-mode response. 
Since a finite external momentum provides an infrared cutoff, we work directly at criticality, $r=0$, and later impose the normalization condition $|\mathbf p|=\mu$ at zero frequency. 
The one-loop correction to $I_R$ is
\begin{equation}
    \Sigma_M(p,0)
    =
    \frac{2g^2}{D}
    \int_k
    \frac{|\mathbf p-\mathbf k|^\sigma-k^\sigma}
    {k^\sigma
    \left[k^\sigma+|\mathbf p-\mathbf k|^\sigma\right]} .
\label{eq:M_self_energy}
\end{equation}
Symmetrizing the integrand under $\mathbf k\rightarrow\mathbf p-\mathbf k$ gives
\begin{equation}
    \Sigma_M(p,0)
    =
    \frac{g^2}{D}
    \int_k
    \frac{
    \left(|\mathbf p-\mathbf k|^\sigma-k^\sigma\right)^2
    }
    {
    k^\sigma |\mathbf p-\mathbf k|^\sigma
    \left[k^\sigma+|\mathbf p-\mathbf k|^\sigma\right]
    } .
\label{eq:M_self_energy_sym}
\end{equation}
The ultraviolet structure follows from the large-momentum expansion $k\gg p$. 
In this limit,
\begin{equation}
    |\mathbf p-\mathbf k|^\sigma-k^\sigma
    =
    -\sigma k^{\sigma-2}\mathbf k\cdot\mathbf p
    +O(p^2),
\end{equation}
while the denominator of
Eq.~\eqref{eq:M_self_energy_sym} approaches $2k^{3\sigma}$.
The leading ultraviolet contribution therefore behaves as
\begin{equation}
    \frac{
    \left(|\mathbf p-\mathbf k|^\sigma-k^\sigma\right)^2
    }
    {
    k^\sigma |\mathbf p-\mathbf k|^\sigma
    \left[k^\sigma+|\mathbf p-\mathbf k|^\sigma\right]
    }
    =
    \frac{\sigma^2}{2}
    \frac{(\mathbf k\cdot\mathbf p)^2}{k^{\sigma+4}}
    +\cdots .
\end{equation}
The ultraviolet expansion is therefore analytic in the external momentum and begins at order $p^2$. 
Since UV counter-terms are determined by this local expansion, no divergence proportional to the nonanalytic operator $p^\sigma$ can be generated for $0<\sigma<2$. 
Consequently,
\begin{equation}
    Z_{\lambda_\sigma}=1
\end{equation}
to one-loop order.
This result holds to all orders in perturbation theory, since higher-order UV counterterms in the conserved-mode response remain analytic in the external momentum.

To extract the analytic divergence, we rescale the loop momentum as
\begin{equation}
    \mathbf k = |\mathbf p|\,\mathbf q .
\end{equation}
Equation~\eqref{eq:M_self_energy_sym} then becomes
\begin{equation}
    \Sigma_M(p,0)
    =
    \frac{g^2}{D}
    |\mathbf p|^{d-\sigma}
    \mathcal J_M(\sigma,d),
\label{eq:M_scaled_self_energy}
\end{equation}
where
\begin{equation}
    \mathcal J_M(\sigma,d)
    =
    \int_q
    \frac{
    \left(
    |\hat{\mathbf p}-\mathbf q|^\sigma-q^\sigma
    \right)^2
    }
    {
    q^\sigma
    |\hat{\mathbf p}-\mathbf q|^\sigma
    \left[
    q^\sigma+|\hat{\mathbf p}-\mathbf q|^\sigma
    \right]
    } .
\label{eq:M_dimensionless_integral}
\end{equation}
Defining
\begin{equation}
    \bar{\epsilon}=\sigma+2-d,
\end{equation}
the overall momentum dependence may be written as
\begin{equation}
    |\mathbf p|^{d-\sigma}
    =
    p^{2-\bar{\epsilon}}.
\end{equation}
The UV singularity of $\mathcal J_M$ is determined by its large-$q$ behavior. 
Using
\begin{equation}
    |\hat{\mathbf p}-\mathbf q|^\sigma-q^\sigma
    =
    -\sigma q^{\sigma-1}
    \hat{\mathbf q}\cdot\hat{\mathbf p}
    +O(q^{\sigma-2}),
\end{equation}
and performing the angular average
\begin{equation}
    \left\langle
    (\hat{\mathbf q}\cdot\hat{\mathbf p})^2
    \right\rangle
    =
    \frac{1}{d},
\end{equation}
we obtain
\begin{equation}
    \mathcal J_M(\sigma,d)
    \big|_{\mathrm{pole}}
    =
    \frac{\sigma^2K_d}{2d}
    \int_1^\infty dq\,
    q^{d-\sigma-3}
    =
    \frac{\sigma^2K_d}{2d}
    \frac{1}{\bar{\epsilon}} .
\label{eq:M_dimensionless_pole}
\end{equation}
Thus the logarithmic ultraviolet singularity occurs at $d=\sigma+2$, and the pole part of the conserved-mode self-energy is
\begin{equation}
    \Sigma_M(p,0)\big|_{\mathrm{pole}}
    =
    \frac{g^2\sigma^2K_d}{2dD}
    \frac{p^{2-\bar{\epsilon}}}
    {\bar{\epsilon}} .
\label{eq:M_p2_pole}
\end{equation}
We extract the local $p^2$ counter-term at the normalization point $|\mathbf p|=\mu$. 
Since
\begin{equation}
    p^{2-\bar{\epsilon}}
    \big|_{p=\mu}
    =
    p^2\mu^{-\bar{\epsilon}},
\end{equation}
the ultraviolet pole relevant for the renormalization of the analytic kinetic coefficient is
\begin{equation}
    \Sigma_M(p,0)\big|_{\mathrm{pole}}
    =
    \frac{g^2\sigma^2K_d}{2dD}
    \frac{\mu^{-\bar{\epsilon}}}
    {\bar{\epsilon}}\,
    p^2 .
\label{eq:M_p2_counterterm}
\end{equation}
Thus, although the nonanalytic $p^\sigma$ kinetic term is not renormalized, the analytic $p^2$ term acquires an ultraviolet counter-term and is generated by the reversible mode coupling even when its bare coefficient vanishes.

In the joint expansion about $\sigma=2$ and $d=4$, the residue of the one-loop pole is evaluated at the expansion point. 
Since
\begin{equation}
    \frac{\sigma^2}{2d}
    =
    \frac{1}{2}
    +O(\epsilon,\delta),
\end{equation}
the corrections to this coefficient contribute only beyond the order retained here. We therefore set $\sigma^2/(2d)=1/2$ in the renormalization factors and RG functions below. 
Using the conventions
\begin{equation}
    \lambda_{\sigma,R}
    =
    Z_{\lambda_\sigma}\lambda_\sigma,
    \qquad
    \lambda_{2,R}
    =
    Z_{\lambda_2}\lambda_2 \mu^\delta,
\end{equation}
we obtain
\begin{equation}
    Z_{\lambda_\sigma}=1,
    \qquad
    Z_{\lambda_2}
    =
    1
    +
    \frac{g^2K_d}{2D\lambda_2}
    \frac{\mu^{-\bar{\epsilon}}}{\bar{\epsilon}}
    +O(g^4).
\label{eq:Z_lambda}
\end{equation}

\subsection{Renormalization of \texorpdfstring{$D$}{D}}
\label{app:D_renormalization}

We next consider the one-loop renormalization of the order-parameter kinetic coefficient $D$. 
In this sector, we work at criticality, $r=0$, and use a finite external momentum $|p|=\mu$ at zero frequency as the normalization condition. 
The one-loop correction to the response kernel is
\begin{equation}
    I_\chi(p,0)-D
    =
    (N-1)g^2
    \int_k
    \frac{1}{
    k^\sigma
    \left[
    Dk^\sigma 
    +\lambda_{\sigma,R}|p-k|^\sigma
    +\lambda_{2,R}\mu^{-\delta}|p-k|^2
    \right]} .
\label{eq:D_loop}
\end{equation}
Rescaling the loop momentum according to $k=|p|q$ then gives
\begin{equation}
    I_\chi(p,0)-D
    =
    \frac{(N-1)g^2}{D}\,
    \mu^{-\epsilon}
    \int_q
    \frac{1}{
    q^\sigma
    \left[
    q^\sigma
    +\rho_\sigma |q-\hat p|^\sigma
    +\rho_2 |q-\hat p|^2
    \right]},
\label{eq:D_loop_rescaled}
\end{equation}
where
\begin{equation}
    \epsilon= 2\sigma-d,
    \qquad
    \rho_\sigma=\frac{\lambda_\sigma}{D},
    \qquad
    \rho_2=\frac{\lambda_2}{D}.
\label{eq:rho_def}
\end{equation}
It is also convenient to define
\begin{equation}
    \delta= 2-\sigma
    =
    \bar{\epsilon}-\epsilon,
\label{eq:delta_def}
\end{equation}
where $\bar{\epsilon}=\sigma+2-d$ was introduced above.

The ultraviolet singularities follow from the large-$q$ behavior of Eq.~\eqref{eq:D_loop_rescaled}. To leading order,
\begin{equation}
    q^\sigma
    +\rho_\sigma |q-\hat p|^\sigma
    +\rho_2 |q-\hat p|^2
    \sim
    q^\sigma
    \left[
    1+\rho_\sigma+\rho_2 q^\delta
    \right],
\end{equation}
and hence the singular part is determined by
\begin{equation}
    \left[I_\chi(p,0)-D\right]_{\mathrm{sing}}
    =
    \frac{(N-1)K_d g^2}{D}\,
    \frac{\mu^{-\epsilon}}{\epsilon}\,
    \Phi\left(
        \frac{\delta}{\epsilon};
        \rho_\sigma,\rho_2
    \right),
\label{eq:D_UV_integral}
\end{equation}
where
\begin{equation}
    \Phi(x;\rho_\sigma,\rho_2)
    =
    \int_0^\infty
    \mathrm{d}s\,
    \frac{e^{-s}}
    {1+\rho_\sigma+\rho_2 e^{xs}} .
\label{eq:Phi_def}
\end{equation}
Here the joint expansion is taken for $\epsilon,\delta\rightarrow0$ with $x=\delta/\epsilon$ held fixed. 
For $\rho_2=0$,
\begin{equation}
    \Phi(x;\rho_\sigma,0)
    =
    \frac{1}{1+\rho_\sigma},
\end{equation}
and the pure long-range result is recovered. 
At the short-range endpoint $\delta=0$,
\begin{equation}
    \Phi(0;\rho_\sigma,\rho_2)
    =
    \frac{1}{1+\rho_\sigma+\rho_2}.
\end{equation}
Using the convention $D_R=Z_DD$, we therefore obtain
\begin{equation}
    Z_D
    =
    1
    +(N-1)K_d\frac{g^2}{D^2}\,
    \frac{\mu^{-\epsilon}}{\epsilon}\,
    \Phi\left(
        \frac{\delta}{\epsilon};
        \rho_\sigma,\rho_2
    \right)
    +O(g^4).
\label{eq:ZD_double}
\end{equation}

\subsection{Renormalization group flow}
\label{app:RG_flow}

We now derive the renormalization group flow from the preceding results. 
We introduce the dimensionless effective mode-coupling strength
\begin{equation}
    h
    =
    K_d\frac{g^2}{D^2}\mu^{-\epsilon},
\label{eq:h_def}
\end{equation}
and define the RG beta functions as
\begin{equation}
    \beta_X
    =
    \left.\mu\frac{\partial X}{\partial\mu}\right|_0 ,
\end{equation}
where the derivative is taken at fixed bare parameters. 
Since the reversible mode coupling has no independent renormalization, the scale dependence of $h$ arises entirely from its canonical dimension and the renormalization of $D$.

Using $D_R=Z_DD$ and keeping the bare parameters fixed, the anomalous dimension is obtained from
\begin{equation}
    \zeta_D
    =
    \left.\mu\frac{\partial\ln D_R}{\partial\mu}\right|_0
    =
    \left.\mu\frac{\partial\ln Z_D}{\partial\mu}\right|_0 .
\end{equation}
To one-loop order, Eq.~\eqref{eq:ZD_double} gives
\begin{equation}
    \ln Z_D
    =
    (N-1)\frac{h}{\epsilon}
    \Phi\left(
        \frac{\delta}{\epsilon};
        \rho_\sigma,\rho_2
    \right)
    +O(h^2).
\end{equation}
When differentiating this expression, only the canonical scale dependence of the couplings is required at this order,
\begin{equation}
    \left.\mu\frac{\partial h}{\partial\mu}\right|_0
    =
    -\epsilon h+O(h^2),
    \qquad
    \left.\mu\frac{\partial\rho_\sigma}{\partial\mu}\right|_0
    =
    O(h),
    \qquad
    \left.\mu\frac{\partial\rho_2}{\partial\mu}\right|_0
    =
    \delta\rho_2+O(h),
\end{equation}
while $\epsilon$ and $\delta$ are fixed. 
Applying the chain rule therefore yields
\begin{equation}
\begin{aligned}
    \zeta_D
    &=
    \frac{N-1}{\epsilon}
    \left[
        -\epsilon h\,
        \Phi\left(
            \frac{\delta}{\epsilon};
            \rho_\sigma,\rho_2
        \right)
        +
        \delta h\rho_2
        \frac{\partial}{\partial\rho_2}
        \Phi\left(
            \frac{\delta}{\epsilon};
            \rho_\sigma,\rho_2
        \right)
    \right]
    +O(h^2)
    \\
    &=
    (N-1)h
    \left[
        -\Phi\left(
            \frac{\delta}{\epsilon};
            \rho_\sigma,\rho_2
        \right)
        +
        \frac{\delta}{\epsilon}\rho_2
        \frac{\partial}{\partial\rho_2}
        \Phi\left(
            \frac{\delta}{\epsilon};
            \rho_\sigma,\rho_2
        \right)
    \right]
    +O(h^2).
\end{aligned}
\label{eq:zeta_D_phi}
\end{equation}
Using the definition in Eq.~\eqref{eq:Phi_def}, one finds
\begin{equation}
    -\Phi(x;\rho_\sigma,\rho_2)
    +
    x\rho_2\frac{\partial\Phi(x;\rho_\sigma,\rho_2)}
    {\partial\rho_2}
    =\int_0^\infty \mathrm{d} s \frac{\partial}{\partial s}\left[\frac{e^{-s}}{1+\rho_\sigma+\rho_2 e^{xs}}\right]
    =-\frac{1}{1+\rho_\sigma+\rho_2},
\end{equation}
and therefore
\begin{equation}
    \zeta_D
    =
    -\frac{(N-1)h}
    {1+\rho_\sigma+\rho_2}
    +O(h^2).
\label{eq:zeta_D}
\end{equation}
Since $\lambda_\sigma$ is not renormalized, the flow of $\rho_\sigma=\lambda_\sigma/D$ follows directly as
\begin{equation}
    \beta_{\rho_\sigma}
    =
    -\rho_\sigma\zeta_D
    =
    \rho_\sigma
    \frac{(N-1)h}
    {1+\rho_\sigma+\rho_2}
    +O(h^2).
\label{eq:beta_rho_sigma}
\end{equation}
Similarly, the effective coupling $h$ obeys
\begin{equation}
    \beta_h
    =
    h\left(-\epsilon-2\zeta_D\right)
    =
    h\left[
        -\epsilon
        +
        \frac{2(N-1)h}
        {1+\rho_\sigma+\rho_2}
    \right]
    +O(h^3).
\label{eq:beta_h}
\end{equation}

For the short-range kinetic coefficient, Eq.~\eqref{eq:Z_lambda} can be written in terms of the dimensionless couplings as
\begin{equation}
    Z_{\lambda_2}
    =
    1
    +
    \frac{1}{2}
    \frac{h}{\rho_2\bar{\epsilon}}
    +O(h^2).
\label{eq:Z_lambda2_dimensionless}
\end{equation}
where $\bar{\epsilon}=\epsilon+\delta$. 
Its anomalous dimension is therefore
\begin{equation}
    \zeta_{\lambda_2}
    =
    \left.\mu\frac{\partial\ln\lambda_{2,R}}{\partial\mu}\right|_0
    =
    \left.\mu\frac{\partial\ln Z_{\lambda_2}}{\partial\mu}\right|_0 +\delta.
\end{equation}
To one-loop order, only the canonical scale dependence $\beta_h=-\epsilon h+O(h^2)$ and $\beta_{\rho_2}=\delta\rho_2+O(h)$ is required inside $Z_{\lambda_2}$. 
Hence,
\begin{equation}
\begin{aligned}
    \zeta_{\lambda_2}
    &=
    \frac{1}{2\bar{\epsilon}}
    \left[
        \frac{-\epsilon h}{\rho_2}
        -
        \frac{h}{\rho_2^2}
        \delta\rho_2
    \right] + \delta
    +O(h^2)
    =
    \delta-\frac{h}{2\rho_2}
    +O(h^2),
\end{aligned}
\label{eq:zeta_lambda2}
\end{equation}
where we used $\bar{\epsilon}=\epsilon+\delta$.

Since $\rho_2=\lambda_2\mu^\delta/D$, its beta function is
\begin{equation}
    \beta_{\rho_2}
    =
    \rho_2
    \left(
        \zeta_{\lambda_2}-\zeta_D
    \right).
\end{equation}
Using Eqs.~\eqref{eq:zeta_D} and \eqref{eq:zeta_lambda2}, we obtain
\begin{equation}
    \beta_{\rho_2}
    =
    \rho_2
    \left[
        \delta
        +
        \frac{(N-1)h}
        {1+\rho_\sigma+\rho_2}
    \right]
    -
    \frac{h}{2}
    +O(h^2).
\label{eq:beta_rho2}
\end{equation}
Equations~\eqref{eq:beta_rho_sigma}--\eqref{eq:beta_rho2} give the one-loop RG flow in the joint expansion in $\epsilon=2\sigma-d$ and $\delta=2-\sigma$.

\subsection{Fixed points and infrared stability}
\label{app:fixed_points}

We now analyze the fixed points of the one-loop flow equations. 
Besides the Gaussian fixed point with $h^*=0$, we focus on the interacting solution with $h^*\neq0$. 
From Eq.~\eqref{eq:beta_rho_sigma}, any finite interacting fixed point requires
\begin{equation}
    \rho_\sigma^*=0.
\end{equation}
Equation~\eqref{eq:beta_h} then gives
\begin{equation}
    \frac{(N-1)h^*}{1+\rho_2^*}
    =
    \frac{\epsilon}{2},
\end{equation}
or equivalently
\begin{equation}
    h^*
    =
    \frac{\epsilon}{2(N-1)}
    \left(1+\rho_2^*\right).
\label{eq:h_fixed}
\end{equation}
Substituting this result into Eq.~\eqref{eq:beta_rho2}, the remaining fixed point condition becomes
\begin{equation}
    \rho_2^*
    \left(
        \delta+\frac{\epsilon}{2}
    \right)
    =
    \frac{h^*}{2}.
\end{equation}
Hence,
\begin{equation}
    \rho_2^*
    =
    \frac{
        \displaystyle
        \frac{\epsilon}{4(N-1)}
    }{
        \displaystyle
        \delta+\frac{\epsilon}{2}
        -
        \frac{\epsilon}{4(N-1)}
    },
\label{eq:rho2_fixed}
\end{equation}
with $h^*$ then determined by Eq.~\eqref{eq:h_fixed}.

At the interacting fixed point, Eq.~\eqref{eq:zeta_D} gives
\begin{equation}
    \zeta_D^*
    =
    -\frac{(N-1)h^*}{1+\rho_2^*}
    =
    -\frac{\epsilon}{2}.
\label{eq:zeta_D_fixed}
\end{equation}
Using $\epsilon=2\sigma-d$, we obtain
\begin{equation}
    z_S
    =
    \sigma-\frac{\epsilon}{2}
    =
    \frac{d}{2}.
\label{eq:zS_fixed}
\end{equation}

For the conserved mode, we consider separately the scaling of the two dissipative contributions. 
Since $Z_{\lambda_\sigma}=1$, the long-range kinetic coefficient does not acquire an anomalous dimension, and therefore
\begin{equation}
    \lambda_{\sigma,R}(p)p^\sigma
    \sim
    p^\sigma .
\label{eq:M_LR_scaling}
\end{equation}
For the short-range contribution, the fixed point condition $\beta_{\rho_2}=0$ with $\rho_2^*\neq0$ implies
\begin{equation}
    \zeta_{\lambda_2}^*
    =
    \zeta_D^*
    =
    -\frac{\epsilon}{2}.
\label{eq:zeta_lambda2_fixed}
\end{equation}
Hence,
\begin{equation}
\begin{aligned}
    \lambda_{2,R}(p)p^2p^{-\delta}
    &\sim
    p^{2-\delta+\zeta_{\lambda_2}^*}
    =
    p^{2-\delta-\epsilon/2}
    =
    p^{\sigma-\epsilon/2}
    =
    p^{d/2}.
\end{aligned}
\end{equation}
For $\epsilon>0$, one has
\begin{equation}
    \frac{d}{2}
    =
    \sigma-\frac{\epsilon}{2}
    <
    \sigma,
\end{equation}
so the fluctuation-generated $p^2$ contribution decays more slowly than the bare $p^\sigma$ contribution as $p\rightarrow0$ and therefore dominates the conserved mode relaxation. 
Thus,
\begin{equation}
    z_M=\frac{d}{2}.
\end{equation}
Together with Eq.~\eqref{eq:zS_fixed}, this yields
\begin{equation}
    z_M=z_S=\frac{d}{2}
\label{eq:strong_scaling}
\end{equation}
to one-loop order.

\end{widetext}

\bibliography{ref}

\end{document}